\documentclass[aps,prfluids,reprint,floatfix,amsmath,amssymb]{revtex4-2}
\usepackage{graphicx,microtype}
\usepackage[hidelinks]{hyperref}
\newcommand{\dd}{\mathrm{d}}
\newcommand{\dA}{\,\dd^2\mathbf{x}}
\newcommand{\ps}{\psi_\sigma}
\newcommand{\av}[1]{\langle #1\rangle}
\newcommand{\IL}{\ensuremath{\mathrm{IL}^{0}\mathrm{QG}}}
\newcommand{\KN}{\mathcal K}
\begin{document}
\title{Does Kelvin circulation production flatten the kinetic energy spectrum?}
\author{Francisco J. Beron-Vera}
\email{fberon@miami.edu}
\affiliation{Department of Atmospheric Sciences, Rosenstiel School of Marine, Atmospheric \& Earth Science, University of Miami, Miami, Florida 33149, USA}

\begin{abstract}
Kelvin circulation production can leave the classical $\smash{k^{-3}}$ kinetic energy spectrum of two-dimensional turbulence intact or lead to a flatter spectrum. We interpret the bathymetric coupling in a thermal quasigeostrophic model as Hamiltonian forcing by a prescribed potential. We distinguish \emph{intrinsic} circulation production by the flow from extrinsic production due to the potential. Assuming local transfer and a constant downscale flux of buoyancy variance, we recover the classical exponent for scale-local intrinsic production without invoking enstrophy conservation. When extrinsic production dominates, we predict a Bolgiano--Obukhov $\smash{k^{-11/5}}$ spectrum. In simulations without the prescribed potential, the slope near $-3$ is also consistent with a nearly constant downscale enstrophy flux. As the amplitude of the potential increases, the spectrum flattens systematically. At intermediate scales, the growth of the mechanical enstrophy flux with wavenumber accounts quantitatively for this flattening. The changes in spectral slope and amplitude suggest an approach to Bolgiano--Obukhov scaling at finite deformation radius.
\end{abstract}
\maketitle

\section{Introduction}
The classical prediction of a $\smash{k^{-3}}$ kinetic energy spectrum in two-dimensional turbulence rests on a downscale transfer of enstrophy at a rate independent of wavenumber \cite{Kraichnan,BoffettaEcke2012}. What becomes of this prediction in a fluid that can generate circulation around a material loop? The answer depends on whether the production reinforces the vorticity already present and on the scales at which it does so. Even a large net source of enstrophy can leave the flux nearly constant over a range that lies entirely beyond the source.

The thermal quasigeostrophic model of an inhomogeneous layer (\IL{}) provides a particularly simple setting in which to ask this question. The model retains horizontal buoyancy variations in a layer of finite mean depth \cite{Ripa1995}. The \IL{} equations are a special case of the more general system derived by Ripa \cite{Ripa1996QG}. Warneford and Dellar \cite{WarnefordDellar2013} subsequently derived the Hamiltonian structure of \IL{} from that of the thermal shallow-water equations. A single area-preserving flow transports buoyancy. The same flow can produce potential vorticity (PV) through a vertically averaged baroclinic torque. Consequently, a quadratic buoyancy integral survives the loss of enstrophy conservation. Both properties follow from the Hamiltonian structure of the thermal model \cite{BeronVera2021Thermal,BeronVeraLuesink2025}.

Numerical solutions exhibit small vortices rolling up along buoyancy fronts. These structures can develop during the evolution of an unstable zonal current \cite{BV21,BV24} or through the misalignment of buoyancy and bathymetric gradients \cite{HolmLuesinkPan2021}. The energy and Casimirs constrain the growth of finite perturbations to certain zonal currents \cite{BV21,BV24}. Those constraints leave open how the kinetic energy of a continuously stirred layer is distributed among scales.

Following Beron-Vera and Olascoaga \cite{BeronVeraOlascoaga2025}, we interpret the bathymetric coupling of Holm et al. \cite{HolmLuesinkPan2021} more generally as Hamiltonian forcing by a prescribed potential. This allows us to distinguish intrinsic circulation production, associated with the evolving streamfunction, from \emph{extrinsic} production, associated with the prescribed potential. The latter suggests a connection with two-dimensional convection, where buoyancy can sustain a Bolgiano--Obukhov spectrum proportional to $\smash{k^{-11/5}}$ \cite{Celani,BoffettaEtAl2012,Samuel}. We vary the Hamiltonian forcing while keeping the nominal rates of stochastic injection fixed and use the mechanical enstrophy budget to assess the resulting spectral flattening.

\section{Kelvin circulation production}
\subsection{Thermal layer}
We consider doubly periodic flow on an $f$ plane, with horizontal domain $\smash{\Omega\simeq\mathbb T^2}$. The active layer has mean thickness $H$ and overlies a deep, quiescent fluid. Let $R=\sqrt{g_b H}/|f_0|$ be the deformation radius, where $g_b$ is the reference reduced gravity and $f_0$ the Coriolis parameter. The streamfunction $\psi$ determines the horizontal velocity $\smash{\mathbf u=\nabla^\perp\psi=(-\psi_y,\psi_x)}$. We express the buoyancy anomaly in streamfunction units as $\ps$, so its dimensional value is $2f_0\ps/H$. The total PV anomaly $\smash{\xi=q+R^{-2}\ps}$ relative to $f_0$ is the sum of mechanical PV $q$ and thermal PV $\smash{R^{-2}\ps}$. We omit the overbars used for the streamfunction and total PV in Refs.~\cite{BV21,BV24}. With $[a,b]=a_xb_y-a_yb_x$, the ideal equations are
\begin{align}
 \partial_t q+[\psi,q]&=R^{-2}[\psi,\ps]+R_0^{-2}[\psi_0,\ps],
 \label{eq:pv}\\
 \partial_t\ps+[\psi,\ps]&=0,\label{eq:adv}\\
 q&=(\nabla^2-R^{-2})\psi .
 \label{eq:inv}
\end{align}
Here $\psi_0$ is a steady prescribed potential with the units of $\psi$, and $R_0$ is an independent coupling length. The terms on the right of \eqref{eq:pv} give the intrinsic and extrinsic circulation production rates per unit area, $S_{\rm int}$ and $S_0$, respectively. Only $S_0$ can initiate motion from rest. Its form is motivated by the baroclinic torque associated with topography \cite{HolmLuesinkPan2021,BeronVeraOlascoaga2025}, but we impose no boundary relief.

With angle brackets denoting the area mean over $\Omega$, the Hamiltonian per unit mass is
\begin{equation}
 \mathcal H=\tfrac12\av{|\nabla\psi|^2+R^{-2}\psi^2}
                +R_0^{-2}\av{\psi_0\ps}.
 \label{eq:energy}
\end{equation}
The Lie--Poisson bracket, familiar from reduced magnetohydrodynamics \cite{MorrisonHazeltine1984} and Euler--Boussinesq convection \cite{Benjamin1984}, reads in the present variables \cite{HolmLuesinkPan2021}
\begin{align}
 \{F,G\}&=\av{(q-R^{-2}\ps)[F_q,G_q]}\notag\\
 &\quad+\av{\ps\bigl([F_q,G_{\ps}]+[F_{\ps},G_q]\bigr)} .
 \label{eq:bracket}
\end{align}
Subscripts denote functional derivatives with respect to the area-mean pairing. Since $\mathcal H_q=-\psi$ and $\smash{\mathcal H_{\ps}}=\smash{R_0^{-2}\psi_0}$, the evolution law $\dd F/\dd t=\{F,\mathcal H\}$ gives \eqref{eq:pv} and \eqref{eq:adv}. The potential enters only through the second term of \eqref{eq:energy}. Hamiltonian forcing thus leaves the \IL{} PV inversion and Lie--Poisson bracket unchanged. For arbitrary smooth functions $f$ and $g$, the Casimirs are \cite{MorrisonHazeltine1984,Benjamin1984}
\begin{equation}
 C_{f,g}:=\av{f(\ps)+q\,g(\ps)} .
 \label{eq:casimirs}
\end{equation}
For zero-mean $\ps$, the buoyancy half-variance is $\smash{\tfrac12 C_{\ps^2,0}}=\smash{\tfrac12\av{\ps^2}}$, with $\smash{f(s)=s^2}$ and $g=0$.

Mechanical energy changes at the rate $-\smash{R_0^{-2}}\av{\psi[\psi_0,\ps]}$. Cyclic integration of the Jacobian and \eqref{eq:adv} give the opposite rate for the second term in \eqref{eq:energy}. Hence a steady potential redistributes energy without supplying net power.

\subsection{From a material loop to a Fourier shell}
Let $\Omega_t\subset\Omega$ be a material region with positively oriented boundary $\partial \Omega_t$. We define the mechanical circulation around $\partial \Omega_t$ by
\begin{equation}
 \KN:=\int_{\Omega_t}q\dA .
 \label{eq:circulation}
\end{equation}
With $S=S_{\rm int}+S_0$, we obtain the Kelvin--Noether circulation theorem \cite[Sec.~2.6]{BeronVeraOlascoaga2025}
\begin{align}
 \dot{\KN}
 &=\int_{\Omega_t}S\dA
 \notag\\
 &=\oint_{\partial \Omega_t}
    (R^{-2}\psi+R_0^{-2}\psi_0)\,\dd\ps .\label{eq:kn}
\end{align}
In particular, circulation is conserved on a material loop of constant buoyancy. By \eqref{eq:inv}, $\KN$ equals the velocity circulation minus $\smash{R^{-2}\int_{\Omega_t}\psi\dA}$. The thermal contribution to total PV integrates to a constant over $\Omega_t$ by \eqref{eq:adv}.

The mechanical enstrophy budget follows directly from \eqref{eq:pv},
\begin{equation}
 \frac{\dd}{\dd t}\int_{\Omega_t}\tfrac12q^2\dA
 =\int_{\Omega_t}q S\dA .
 \label{eq:qS}
\end{equation}
The extrinsic contribution to the domain-mean enstrophy tendency is $\av{qS_0}=\smash{R_0^{-2}}\av{q[\psi_0,\ps]}$. This quantity can have either sign even when $S_0$ is the sole source of circulation ($R\to\infty$ at fixed $R_0$). Even a strong source can yield little net production because positive and negative contributions to $\av{qS_0}$ can cancel.

To resolve production by scale over $\Omega$, we take the Fourier transform of \eqref{eq:pv}, multiply by the complex conjugate of $\smash{\widehat{q}}$, and take the real part. For each wavevector $\mathbf k$ with wavenumber $k:=|\mathbf k|$, this gives
\begin{equation}
 \tfrac12\partial_t|\widehat{q}|^2
 +\operatorname{Re}\bigl(\widehat{q}^{\,*}\widehat{[\psi,q]}\bigr)
 =\operatorname{Re}\bigl(\widehat{q}^{\,*}\widehat S\bigr).
 \label{eq:modal-enstrophy}
\end{equation}
We normalize Fourier coefficients by domain area and include both signs of each wavevector. The mechanical enstrophy spectrum, its downscale advective flux, and the production spectrum are, respectively,
\begin{align}
 Z_q(k)&:=\frac{1}{2\Delta k}\sum_{\mathbf k'\in\mathrm{shell}}|\widehat q|^2,
 \label{eq:enstrophy-spectrum}\\
 \Pi_q(k)&:=\sum_{|\mathbf k'|<k}\operatorname{Re}\bigl(\widehat q^{\,*}\widehat{[\psi,q]}\bigr),
 \label{eq:enstrophy-flux}\\
 P(k)&:=\frac{1}{\Delta k}\sum_{\mathbf k'\in\mathrm{shell}}\operatorname{Re}\bigl(\widehat q^{\,*}\widehat S\bigr).
 \label{eq:cospec}
\end{align}
All Fourier coefficients are evaluated at $\mathbf k'$. The shell contains modes with $k-\Delta k/2\le|\mathbf k'|<k+\Delta k/2$. The cospectrum $P$ of $q$ and $S$ satisfies $\sum_k P(k)\Delta k=\av{qS}$ by Parseval's identity. We write $P=P_{\rm int}+P_0$, where the intrinsic and extrinsic enstrophy production spectra are the cospectra of $q$ with $S_{\rm int}$ and $S_0$, respectively.

The shell sum of the advective term in \eqref{eq:modal-enstrophy} is the outgoing flux minus the incoming flux. Dividing by $\Delta k$ gives $\partial_k\Pi_q$ in continuous spectral notation \cite[Eq.~(2.16)]{GkioulekasTung2007}. Including stochastic injection $F_q$ and dissipative loss $D_q$, we obtain
\begin{equation}
 \partial_t Z_q+\partial_k\Pi_q=P+F_q-D_q .
 \label{eq:budget}
\end{equation}
For a statistically stationary band with negligible direct input and loss, the time means satisfy
\begin{equation}
 \Pi_q(k_2)-\Pi_q(k_1)\approx\int_{k_1}^{k_2}P(k)\,\dd k.
 \label{eq:band}
\end{equation}
A source below $k_1$ can raise the incoming flux without affecting its increase across the band. This is why we compare both edges of the same band in each simulation.

\section{Spectral phenomenology}
\subsection{Variable mechanical enstrophy flux}
Normalize the isotropic kinetic energy spectrum by $\smash{\int_0^\infty E(k)\,\dd k=\tfrac12\av{|\mathbf u|^2}}$. A subscript $k$ denotes a root-mean-square amplitude in a band $[ak,k/a]$ with fixed $0<a<1$. Since the band width is proportional to $k$, a power-law spectrum satisfies
\begin{equation}
 \tfrac12 u_k^2=\int_{ak}^{k/a}E(k')\,\dd k'\sim kE(k).
 \label{eq:band-energy}
\end{equation}

The advective term in \eqref{eq:modal-enstrophy} contains two factors of $q$ and one of $\psi$. For interactions among modes of comparable wavenumber $k$, the two gradients in $[\psi,q]$ give a characteristic magnitude $(k\psi_k)(kq_k)$. Since $k\psi_k\sim u_k$, advection acts at the turnover rate $\smash{\tau_k^{-1}\sim ku_k}$. Contributions from different triads can have either sign. We assume that local interactions dominate the downscale flux and that a scale-independent fraction of the enstrophy in the band crosses $k$ in one turnover time. Using $\smash{q_k\sim k^2\psi_k\sim ku_k}$ from \eqref{eq:inv} for $kR\gg1$, we obtain
\begin{equation}
 \Pi_q(k)\sim q_k^2/\tau_k\sim ku_k q_k^2\sim k^3u_k^3 .
\end{equation}
The variable-flux estimate used for two-dimensional turbulence with Ekman friction \cite{Verma} consequently gives
\begin{equation}
 E(k)\sim k^{-3}\Pi_q(k)^{2/3}.
 \label{eq:variable}
\end{equation}
In a statistically stationary range with negligible stochastic injection and dissipation, \eqref{eq:budget} gives $\partial_k\Pi_q\approx P$ for the time means. Assuming a positive flux and a scale-independent coefficient, we take the logarithmic derivative of \eqref{eq:variable} and substitute this relation to obtain
\begin{equation}
 \frac{\dd\log E}{\dd\log k}\approx
 -3+\frac{2}{3}\frac{kP(k)}{\Pi_q(k)} .
 \label{eq:slope}
\end{equation}
In Verma's model \cite{Verma}, $P=0$ and Ekman friction contributes $2\alpha Z_q$ to $D_q$, where $\alpha$ is the drag coefficient. The resulting decrease in downscale flux steepens the spectrum. Here circulation production can have either sign. Equation~\eqref{eq:slope} predicts a spectrum shallower than $\smash{k^{-3}}$ where $P>0$, i.e., where circulation production reinforces mechanical PV fluctuations.

The budget \eqref{eq:budget} holds independently of this closure. In particular, a growing flux can coexist with a steepening spectrum if the transfer time departs from the turnover estimate.

\subsection{Constant buoyancy-variance flux}

An independent estimate of the kinetic energy spectrum exploits the conservation of buoyancy half-variance, the Casimir $\smash{\tfrac12 C_{\ps^2,0}}$ in \eqref{eq:casimirs}. Since $\ps$ is materially conserved by \eqref{eq:adv}, advection redistributes its variance among scales without creating or destroying it. In a statistically stationary range with negligible direct injection and dissipation, the mean downscale flux $\chi$ of buoyancy half-variance is therefore independent of wavenumber, even when $\Pi_q$ varies. Assuming local transfer over the turnover time $\tau_k$, we obtain
\begin{equation}
 \chi\sim\psi_{\sigma,k}^2/\tau_k\sim ku_k\psi_{\sigma,k}^2.
 \label{eq:chi}
\end{equation}
The inversion \eqref{eq:inv} relates $q_k$ to $u_k$ but leaves $\psi_{\sigma,k}$ undetermined. To close the estimate, consider a loop of size $\smash{k^{-1}\ll R}$. By \eqref{eq:circulation}, the band around $k$ contributes an amount of order $\smash{k^{-2}q_k\sim u_k/k}$ to the mechanical circulation $\KN$. Suppose that production changes $\KN$ by this amount over $\tau_k$. The circulation tendency $\smash{\dot{\KN}}$ on the left of \eqref{eq:kn} is then of order $\smash{(u_k/k)/\tau_k\sim u_k^2}$. This assumption is stronger than the circulation theorem. For example, a material loop in ideal two-dimensional Euler flow turns over while conserving circulation.

\subsubsection{Scale-local intrinsic production}
Suppose intrinsic production dominates and is driven by velocities in the band around $k$. Then the variation of $\psi$ around the loop is of order $u_k/k$. In the absence of substantial cancellation, the circulation theorem \eqref{eq:kn} gives
\begin{equation}
 u_k^2\sim R^{-2}(u_k/k)\psi_{\sigma,k}.
 \label{eq:local}
\end{equation}
Eliminating $\psi_{\sigma,k}$ between \eqref{eq:chi} and \eqref{eq:local} and using the band energy \eqref{eq:band-energy} yields
\begin{equation}
 E(k)\sim R^{-8/3}\chi^{2/3} k^{-3}.
 \label{eq:intrinsic}
\end{equation}
This reproduces the classical exponent without invoking conservation of enstrophy. The $-3$ slope itself is marginal for locality, so this agreement cannot identify the mechanism.

\subsubsection{Extrinsic production}
Consider a loop over which the prescribed gradient $\nabla\psi_0$ is approximately uniform and nonzero. When extrinsic production dominates, the circulation theorem \eqref{eq:kn} and the flux estimate \eqref{eq:chi} give
\begin{align}
 u_k^2&\sim R_0^{-2}|\nabla\psi_0|\psi_{\sigma,k}/k,\\
 E(k)&\sim (R_0^{-2}|\nabla\psi_0|)^{4/5}
             \chi^{2/5} k^{-11/5}.
 \label{eq:bo}
\end{align}
Intrinsic production by a large-scale velocity acting on the buoyancy gradient could yield the same exponent if buoyancy variance still transfers locally. Neither balance requires a downscale kinetic energy cascade.

Equation~\eqref{eq:bo} recovers the Bolgiano--Obukhov scaling for convection in a vertical plane \cite{Celani,Samuel}. The connection can be made exact at the equation level \cite{HolmLuesinkPan2021,HP}. Take $R\to\infty$ at fixed $R_0$ and prescribe $\psi_0=-Uy$ in a channel. Equation~\eqref{eq:pv} becomes
\begin{equation}
 \partial_t\nabla^2\psi+[\psi,\nabla^2\psi]
       =(U/R_0^2)\partial_x\ps .
\end{equation}
Relabeling $y$ as height and $\smash{(U/R_0^2)\ps}$ as buoyancy recovers inviscid, nondiffusive Euler--Boussinesq convection with \eqref{eq:adv}. On $\Omega$, a uniform potential gradient is only a local approximation. If $R_0=R$ throughout the limit, both sources vanish for fixed potentials and one obtains two-dimensional Euler flow with a passive scalar.

\begin{figure*}[t]
 \includegraphics[width=.755\textwidth]{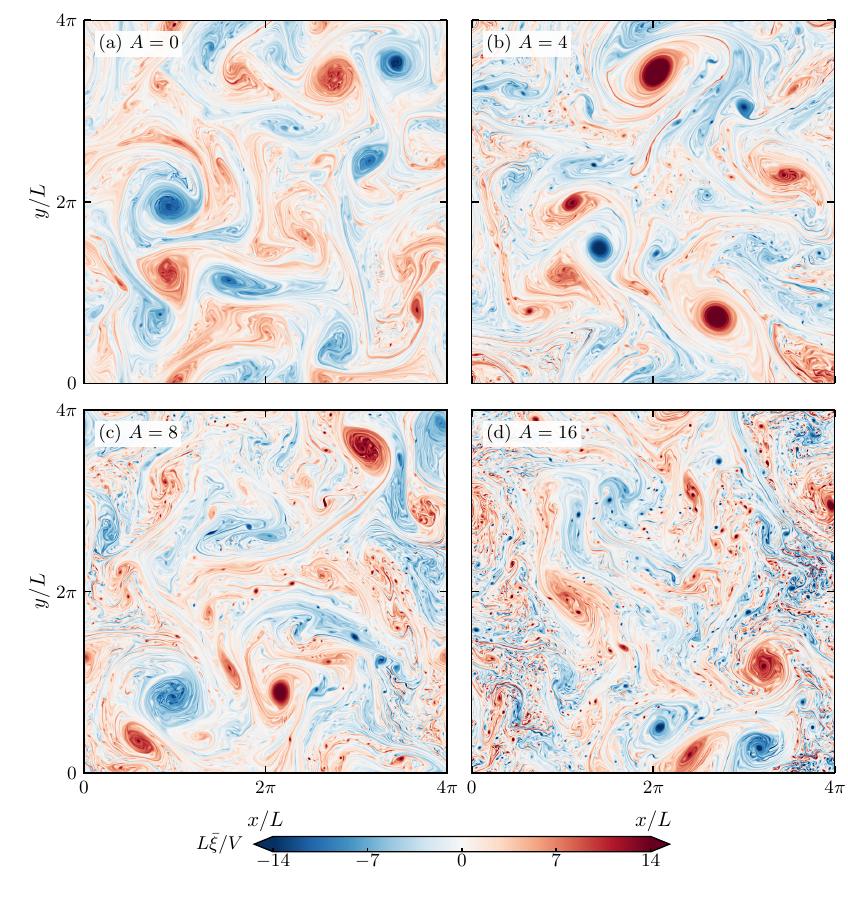}
 \caption{Total PV anomaly at $tV/L=120$ for increasing $A$.}
 \label{fig:pv}
\end{figure*}

\begin{figure*}[t]
 \includegraphics[width=\textwidth]{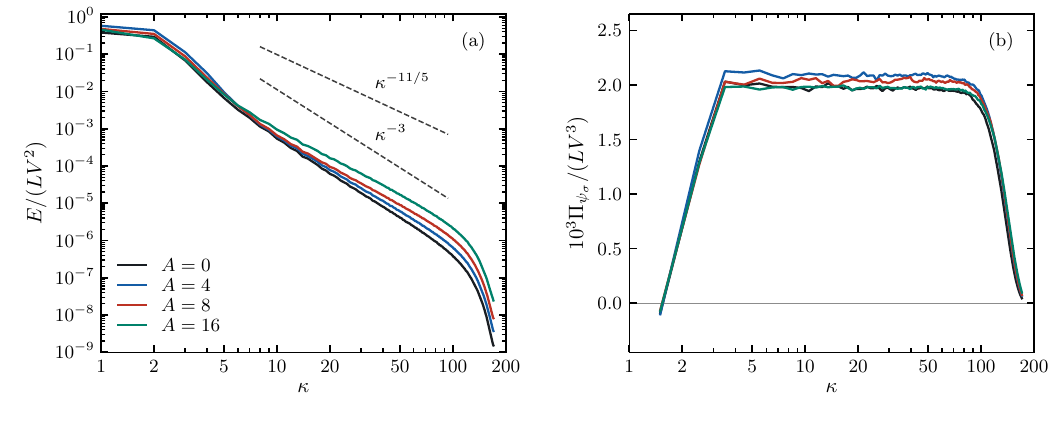}
 \caption{Time-averaged (a) kinetic energy spectra and (b) downscale fluxes of buoyancy half-variance for increasing $A$.}
 \label{fig:spectra}
\end{figure*}

\section{Numerical experiments}
\subsection{Varying the Hamiltonian forcing}
We integrate the equations for $q$ and $\ps$ on $\Omega$ with period $4\pi L$ in each direction, using length and velocity units $L$ and $V$. We use the dimensionless wavenumber $\kappa:=kL$ throughout the numerical experiments. We set $R=R_0=\sqrt{10}L$ and vary the dimensionless amplitude $A$ of the Hamiltonian forcing
\begin{equation}
 \psi_0(x)=-\frac{ALV}{2}\sum_{j=1}^3\frac{1}{j}
                   \cos\frac{jx}{2L}.
 \label{eq:profile}
\end{equation}
All three harmonics contribute equally to the amplitude of $\nabla\psi_0$ and lie below the band of stochastic injection. We compare $A=0$, 4, 8, and 16. Only intrinsic production remains at $A=0$.

We stir both fields independently with Gaussian noise, white in time. Each field receives equal variance per independent conjugate pair on the 18 pairs in $2\le\kappa\le2.5$. The nominal rates of injection into the half-variances of $q$ and $\ps$ are $\smash{0.20665\,V^3/L^3}$ and $\smash{0.0020911\,LV^3}$, respectively. The corresponding mean mechanical energy input is $\smash{0.041\,V^3/L}$. Since the stochastic forcing and the prescribed potential have disjoint Fourier support, the stochastic increments make no direct contribution to the second term in \eqref{eq:energy}.

We evaluate the Jacobians pseudospectrally, retaining Fourier indices of magnitude less than $N/3$ in each direction on an $\smash{N^2}$ grid. The two fields have the same linear damping rate,
\begin{equation}
 \frac{V}{L}\left(0.12\,\mathbf{1}_{\kappa\le1}
       +\left(\frac{\kappa}{0.7\kappa_{\max}}\right)^8\right),
\end{equation}
where $\smash{\kappa_{\max}=\tfrac12\lfloor(N-1)/3\rfloor}$. An integrating factor treats the linear terms. We use fourth-order Runge--Kutta time stepping with a target Courant number of 0.4 and apply the stochastic increments after each step.

All four $\smash{1024^2}$ simulations start from developed turbulent states. We use the final states at $A=4$ and 8 to initialize the runs at $A=8$ and 16, respectively. We analyze one realization per amplitude over the final $80L/V$ of each $120L/V$ integration. Over this interval the mean rate of decrease of the Hamiltonian amounts to 3\%--8\% of the energy input.

\subsection{Potential vorticity structure}
Figure~\ref{fig:pv} shows thin sheets and curled filaments in the total PV anomaly $\xi$ even at $A=0$. Finer structures become more prominent as $A$ increases. For $A=0$, 4, 8, and 16, the time-averaged rms gradient of $\xi$ is 87, 110, 142, and 200 in units of $\smash{V/L^2}$, respectively. Even after removing modes with $\kappa>60$, the rms gradient nearly doubles from 43 to 82 between $A=0$ and 16. This sharpening suggests a relative enhancement of kinetic energy at high wavenumbers.

\subsection{Kinetic energy spectra and buoyancy-variance flux}
Figure~\ref{fig:spectra}(a) confirms that the kinetic energy spectrum flattens as $A$ increases. We group Fourier modes in shells of unit width in $\kappa$ centered on integers. We plot $\smash{E(\kappa/L)/(LV^2)}$ at shell centers and evaluate fluxes and cumulative production at the outer shell edges.

Both spectral predictions, \eqref{eq:intrinsic} and \eqref{eq:bo}, assume a constant downscale flux $\chi$ of buoyancy half-variance. Figure~\ref{fig:spectra}(b) shows a broad plateau in $\Pi_{\psi_\sigma}(k)$ extending at least from shell 4 through shell 99 in all four runs. The plateau height remains close to $\smash{0.002\,LV^3}$ as $A$ increases. What changes markedly is the flux of mechanical enstrophy.

\begin{figure*}[t]
 \centering\includegraphics[width=.92\textwidth]{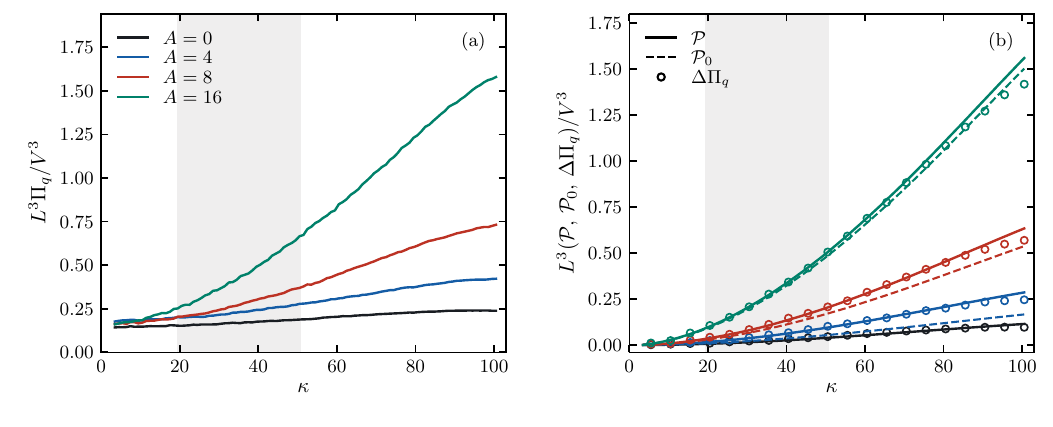}
 \caption{(a) Downscale mechanical enstrophy flux. (b) Flux increase above the stochastic forcing band (circles) compared with cumulative enstrophy production from both sources (solid) and from the extrinsic source alone (dashed). Shading marks shells 20--50.}
 \label{fig:flux}
\end{figure*}

\subsection{Production within a band}
The downscale mechanical enstrophy flux increases across intermediate scales at all four amplitudes [Fig.~\ref{fig:flux}(a)]. Despite identical nominal stochastic inputs, the realized mechanical enstrophy inputs range from 0.170 to 0.201 in units of $\smash{V^3/L^3}$. To isolate the flux increase above the stochastic forcing band, we take $k_0=3.5/L$ and define
\begin{equation}
 \Delta\Pi_q:=\Pi_q(k)-\Pi_q(k_0),\quad
 \mathcal P:=\int_{k_0}^{k}P(k')\,\dd k' .
\end{equation}
The dashed curves in Fig.~\ref{fig:flux}(b) give the cumulative extrinsic production $\mathcal P_0$, obtained by integrating $P_0$ over the same interval. We use trapezoidal time averages in Fig.~\ref{fig:flux}.

The flux gain tracks cumulative production until dissipation grows [Fig.~\ref{fig:flux}(b)]. At $A=16$, the extrinsic source alone generates more mechanical enstrophy within shells 20--50 than enters from larger scales. Predicting the spectral slope also requires an estimate of the transfer time.

\subsection{How much flattening does the flux explain?}
If the enstrophy flux grows as $\smash{\Pi_q\propto k^\gamma}$, the variable-flux estimate \eqref{eq:variable} predicts
\begin{equation}
 E(k)\propto k^{m_\Pi},\qquad m_\Pi=-3+\tfrac23\gamma .
 \label{eq:flux-slope}
\end{equation}
A constant flux gives a slope of $-3$. For a growing flux, $2\gamma/3$ measures the predicted flattening relative to $-3$.

\begin{figure*}[t]\centering
 \includegraphics[width=.47\textwidth]{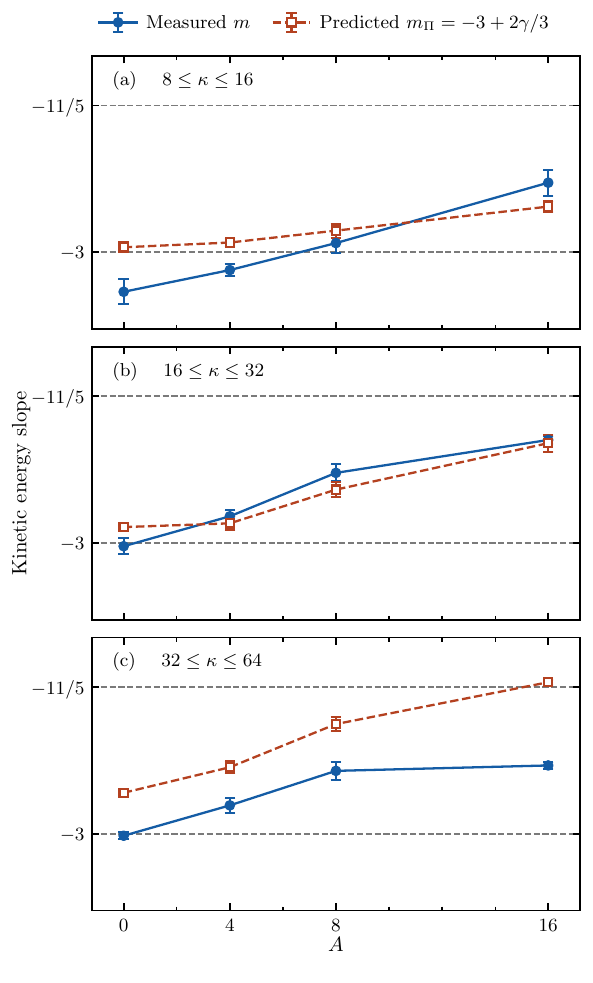}
 \caption{Measured and predicted kinetic energy slopes. Error bars give the sample standard deviation over four successive intervals of duration $20L/V$.}
 \label{fig:slopes}
\end{figure*}

We fit $\smash{\Pi_q\propto k^\gamma}$ and $\smash{E\propto k^m}$ separately to the time-averaged spectra over the same shells, using least squares in logarithmic coordinates with equal weight per shell. We use $\gamma$ alone to predict $m_\Pi$ and compare it with the directly measured slope $m$.

Figure~\ref{fig:slopes} compares the slopes in three successive octaves above the stochastic forcing band. The measured spectrum flattens with increasing $A$ in all three. The flux estimate underpredicts the change from $A=0$ to 16 in the first octave and overpredicts it in the last.

The agreement is closest over $16\le\kappa\le32$ [Fig.~\ref{fig:slopes}(b)]. The measured slope rises from $-3.02$ at $A=0$ to $-2.44$ at $A=16$. At this amplitude the flux estimate predicts $-2.46$. The trend is toward the Bolgiano--Obukhov slope of $-11/5$, which \eqref{eq:flux-slope} gives for $\gamma=6/5$.

Since $|\nabla\psi_0|\propto A$ by \eqref{eq:profile}, \eqref{eq:bo} gives $E_A(k)\propto\smash{A^{4/5}\chi_A^{2/5}k^{-11/5}}$. At fixed $k$, the factor $\smash{k^{-11/5}}$ cancels in the ratio. Assuming a common dimensionless coefficient, we double $A$ and correct for differences in buoyancy flux to obtain
\begin{equation}
 \frac{E_{2A}(k)}{E_A(k)}
 \left(\frac{\chi_A}{\chi_{2A}}\right)^{2/5}
 \approx 2^{4/5}\approx1.74 .
\end{equation}
Subscripts denote the amplitude $A$ of the prescribed potential. We estimate $\chi_8$ and $\chi_{16}$ from the buoyancy flux in each shell. Over $16\le\kappa\le32$ the corrected ratio ranges from 1.64 to 1.87. Its geometric mean, 1.78, is close to the predicted 1.74.

\raggedbottom
\section{Conclusions}
Kelvin circulation production alone does not imply spectral flattening. With local transfer and constant buoyancy-variance flux, scale-local intrinsic production gives $\smash{E(k)\propto k^{-3}}$ and dominant extrinsic production gives $\smash{E(k)\propto k^{-11/5}}$. The velocity $u_k$ in the first balance varies with scale, whereas the prescribed gradient $|\nabla\psi_0|$ in the second is nearly uniform over the loop.

At $A=0$, only intrinsic production remains. The observed slope near $-3$ is consistent with both the scale-local intrinsic balance and a nearly constant downscale enstrophy flux. The slope alone cannot distinguish the two.

The spectrum flattens in all three octaves as $A$ increases. At large $A$, the extrinsic source reinforces mechanical PV at intermediate scales, accounting for most of the flux increase there. This increase in enstrophy flux requires no net energy input from the prescribed potential. The two terms in \eqref{eq:energy} exchange energy while their sum remains constant in the ideal dynamics. For $kR\gg1$, $\smash{Z_q(k)\sim k^2E(k)}$, so little kinetic energy is needed to carry substantial enstrophy at high wavenumbers.

Over $16\le\kappa\le32$, the growth of the enstrophy flux predicts the kinetic energy slope well. The trend toward $-11/5$ and the change in spectral amplitude upon doubling $A$ from 8 to 16 suggest that the Bolgiano--Obukhov balance familiar from convection in a vertical plane may also arise in a rotating horizontal flow at finite deformation radius.

These results also bear on the interpretation of observed upper-ocean kinetic energy spectra \cite{CalliesFerrari2013,CalliesEtAl2015}. Surface quasigeostrophic turbulence provides a familiar mechanism for generating spectra shallower than $\smash{k^{-3}}$ within geostrophic balance \cite{HeldEtAl1995}. The present results suggest another, involving Kelvin circulation production in a thermally inhomogeneous layer. Assessing its oceanographic relevance calls for examining the scale-dependent correlation between mechanical PV and circulation production.

\section*{Data availability}
No external datasets were used. The code and input parameters used to generate the simulations and figures are available from the author upon reasonable request.

\bibliographystyle{apsrev4-2}
\bibliography{IL0turb}

@article{Ripa1995,
  author = {Ripa, Pedro},
  title = {On improving a one-layer ocean model with thermodynamics},
  journal = {J. Fluid Mech.},
  volume = {303},
  pages = {169--201},
  year = {1995}
}

@article{Ripa1996QG,
  author = {Ripa, Pedro},
  title = {Low frequency approximation of a vertically averaged ocean model with thermodynamics},
  journal = {Revista Mexicana de F{\'i}sica},
  volume = {42},
  pages = {117--135},
  year = {1996}
}

@article{BeronVera2021Thermal,
  author = {Beron-Vera, Francisco J.},
  title = {Extended shallow-water theories with thermodynamics and geometry},
  journal = {Phys. Fluids},
  volume = {33},
  pages = {106605},
  year = {2021}
}

@article{BeronVeraOlascoaga2025,
  author = {Beron-Vera, Francisco J. and Olascoaga, M. Josefina},
  title = {Properties and baroclinic instability of stratified thermal upper-ocean flow},
  journal = {Revista Mexicana de F{\'i}sica},
  volume = {71},
  pages = {050601},
  year = {2025},
  doi = {10.31349/RevMexFis.71.050601}
}

@article{BeronVeraLuesink2025,
  author = {Beron-Vera, Francisco J. and Luesink, Erwin},
  title = {Dual {Euler--Poincar{\'e}/Lie--Poisson} formulation of subinertial stratified thermal ocean flow with identification of {Casimirs} as {Noether} quantities},
  journal = {J. Math. Phys.},
  volume = {66},
  pages = {093102},
  year = {2025},
  doi = {10.1063/5.0252058}
}

@article{HolmLuesinkPan2021,
  author = {Holm, Darryl D. and Luesink, Erwin and Pan, Wei},
  title = {Stochastic mesoscale circulation dynamics in the thermal ocean},
  journal = {Phys. Fluids},
  volume = {33},
  pages = {046603},
  year = {2021},
  doi = {10.1063/5.0040026}
}

@article{Kraichnan,author={Kraichnan, Robert H.},title={Inertial ranges in two-dimensional turbulence},journal={Phys. Fluids},volume={10},pages={1417},year={1967},doi={10.1063/1.1762301}}

@article{Verma,author={Verma, Mahendra K.},title={Variable enstrophy flux and energy spectrum in two-dimensional turbulence with {Ekman} friction},journal={EPL},volume={98},pages={14003},year={2012},doi={10.1209/0295-5075/98/14003}}

@article{BV21,author={Beron-Vera, Francisco J.},title={Nonlinear saturation of thermal instabilities},journal={Phys. Fluids},volume={33},pages={036608},year={2021},doi={10.1063/5.0045191}}

@article{BV24,author={Beron-Vera, Francisco J.},title={On a priori bounding the growth of thermal instability waves},journal={Phys. Fluids},volume={36},pages={041702},year={2024},doi={10.1063/5.0205583}}

@article{HP,author={Holm, Darryl D. and Pan, Wei},title={Deterministic and stochastic {Euler--Boussinesq} convection},journal={Physica D},volume={444},pages={133584},year={2023},doi={10.1016/j.physd.2022.133584}}

@article{Celani,author={Celani, Antonio and Matsumoto, Takeshi and Mazzino, Andrea and Vergassola, Massimo},title={Scaling and universality in turbulent convection},journal={Phys. Rev. Lett.},volume={88},pages={054503},year={2002},doi={10.1103/PhysRevLett.88.054503}}

@article{Samuel,author={Samuel, Roshan and Verma, Mahendra K.},title={{Bolgiano--Obukhov} scaling in two-dimensional {Rayleigh--Bénard} convection at extreme {Rayleigh} numbers},journal={Phys. Rev. Fluids},volume={9},pages={023502},year={2024},doi={10.1103/PhysRevFluids.9.023502}}

@article{GkioulekasTung2007,
  author = {Gkioulekas, Eleftherios and Tung, Ka Kit},
  title = {Is the subdominant part of the energy spectrum due to downscale energy cascade hidden in quasi-geostrophic turbulence?},
  journal = {Discrete Contin. Dyn. Syst. B},
  volume = {7},
  pages = {293--314},
  year = {2007},
  doi = {10.3934/dcdsb.2007.7.293}
}

@article{BoffettaEcke2012,author={Boffetta, Guido and Ecke, Robert E.},title={Two-dimensional turbulence},journal={Annu. Rev. Fluid Mech.},volume={44},pages={427--451},year={2012},doi={10.1146/annurev-fluid-120710-101240}}

@article{BoffettaEtAl2012,author={Boffetta, G. and De Lillo, F. and Mazzino, A. and Musacchio, S.},title={Bolgiano scale in confined {Rayleigh--Taylor} turbulence},journal={J. Fluid Mech.},volume={690},pages={426--440},year={2012},doi={10.1017/jfm.2011.446}}

@article{CalliesFerrari2013,author={Callies, J{\"o}rn and Ferrari, Raffaele},title={Interpreting energy and tracer spectra of upper-ocean turbulence in the submesoscale range (1--200 km)},journal={J. Phys. Oceanogr.},volume={43},pages={2456--2474},year={2013},doi={10.1175/JPO-D-13-063.1}}

@article{CalliesEtAl2015,author={Callies, J{\"o}rn and Ferrari, Raffaele and Klymak, Jody M. and Gula, Jonathan},title={Seasonality in submesoscale turbulence},journal={Nat. Commun.},volume={6},pages={6862},year={2015},doi={10.1038/ncomms7862}}

@article{HeldEtAl1995,author={Held, Isaac M. and Pierrehumbert, Raymond T. and Garner, Stephen T. and Swanson, Kyle L.},title={Surface quasi-geostrophic dynamics},journal={J. Fluid Mech.},volume={282},pages={1--20},year={1995},doi={10.1017/S0022112095000012}}

@article{WarnefordDellar2013,author={Warneford, E. S. and Dellar, P. J.},title={The quasi-geostrophic theory of the thermal shallow water equations},journal={J. Fluid Mech.},volume={723},pages={374--403},year={2013},doi={10.1017/jfm.2013.101}}

@article{MorrisonHazeltine1984,author={Morrison, P. J. and Hazeltine, R. D.},title={Hamiltonian formulation of reduced magnetohydrodynamics},journal={Phys. Fluids},volume={27},pages={886--897},year={1984},doi={10.1063/1.864718}}

@article{Benjamin1984,author={Benjamin, T. B.},title={Impulse, flow force and variational principles},journal={IMA J. Appl. Math.},volume={32},pages={3--68},year={1984},doi={10.1093/imamat/32.1-3.3}}
\end{document}